\documentclass[11pt]{article}
\usepackage[utf8]{inputenc}
\usepackage[T1]{fontenc}
\usepackage{lmodern,microtype,amsmath,amssymb,amsthm,graphicx,booktabs}
\usepackage[margin=1in]{geometry}
\usepackage{newunicodechar}
\usepackage{float}
\usepackage{xurl}
\usepackage[hidelinks]{hyperref}
\newunicodechar{×}{\ensuremath{\times}}
\newunicodechar{−}{\ensuremath{-}}
\newunicodechar{·}{\ensuremath{\cdot}}
\newunicodechar{≤}{\ensuremath{\le}}
\newunicodechar{→}{\ensuremath{\to}}
\newunicodechar{∎}{\ensuremath{\blacksquare}}
\newtheorem{theorem}{Theorem}
\title{Boulder Dash is Turing-complete}
\author{Soroush Hajizadeh \and Michael S. Lawrence}
\date{}
\begin{document}
\maketitle
\vspace{-6.5ex}
\begin{center}
\small Broad Institute of Harvard and MIT, 415 Main Street, Cambridge, MA 02142, USA\\
Harvard Medical School, 25 Shattuck Street, Boston, MA 02115, USA\\
Krantz Family Center for Cancer Research, Massachusetts General Hospital,\\
149 13th Street, Charlestown, MA 02129, USA\\[0.7ex]
\texttt{shajizadeh@mgh.harvard.edu} \qquad \texttt{mslawrence@mgh.harvard.edu}\\[1.5ex]
\normalsize December 2026
\end{center}
\vspace{0.5ex}
\begin{abstract}

We show that the cave dynamics of the spelunking computer game Boulder Dash (First Star Software, 1984) are Turing-complete, using three of the game's elements: fireflies, butterflies and brick walls. Previous work showed that deciding whether a Boulder Dash level can be solved is NP-hard. Here we ask something else: if you leave a Boulder Dash cave to run on its own, can it carry out any computation?

It can. We show this by implementing Rule 110, an elementary cellular automaton known to be computationally universal, inside a Boulder Dash cave. Our construction uses \emph{gliders}, small groups of flies that travel together; \emph{springs}, looping fly pairs that release gliders when struck; \emph{eaters}, stationary flies that absorb gliders; and \emph{fiber}, a fly racing along a wall. One cell of Rule 110 is carried out by 60 flies and 98 wall squares occupying about 340 × 80 cave squares. We tile identical copies of this cell as a lattice, such that each cell's output serves as the input to three contiguous cells in the next generation.

Starting from a single input glider representing a ``1'' cell, we simulated 200 generations of Rule 110 in Boulder Dash: 20,700 cells in total. Every cell produced the correct Rule 110 value. To illustrate the computational operations of Rule 110, we also initiated the lattice with a long input row encoding three gliders of Rule 110 embedded in the repeating ``ether'' pattern, with the gliders arranged such that they approach each other, collide, and transform into a glider gun that then fires gliders at regular intervals. This more complex simulation is initiated by releasing a single firefly that runs along a track through the input cells like a burning fuse, triggering each ``1'' input cell to release its glider at exactly the right moment. This much larger simulation, 488,601 cells in total, also produced exactly the correct result, illustrating again that Boulder Dash is capable of running Rule 110. Since Rule 110 is proven to be computationally universal on an unbounded lattice, thus so is Boulder Dash on an unbounded cave, providing another example of Turing completeness in an unexpectedly simple context.

\end{abstract}

\section{Introduction}

Turing machines are the standard mathematical model of computation: by the Church--Turing thesis \cite{r21,r20}, anything that can be computed by an algorithm can be computed by a Turing machine. A system that can simulate any Turing machine, given unlimited time and space, can therefore carry out any algorithm, and is called computationally universal, or Turing-complete. Remarkably simple systems have been found to possess this property: Conway's Game of Life \cite{r10,r11}, Wolfram's Rule 110 \cite{r9}, Langton's Ant \cite{r18}, and even the rules of games such as Minesweeper \cite{r7} and Magic: The Gathering \cite{r8}. Here we show that the classic video game Boulder Dash also belongs to this club.

Boulder Dash was created by Peter Liepa with Chris Gray in 1984, published by First Star Software for Atari 8-bit computers and quickly ported to most other home computers and consoles of the era \cite{r1}. The player steers Rockford through a cave of boulders, dirt, and walls, on a mission to collect diamonds, while avoiding dangers such as the smothering amoeba, and explosive fireflies and butterflies. All of the cave's elements are arranged on a grid of squares that updates once per frame.

This paper focuses on two biological elements of the Boulder Dash cave: fireflies and butterflies. Flies are mobile, moving through the cave one square per frame according to their rules: a firefly always prefers to turn left, and a butterfly always prefers to turn right \cite{r2}. In a typical Boulder Dash cave, flies usually act independently, patrolling a tunnel, circling along a wall, or looping endlessly in open space. Flies that are close together block one another, and groups of flies show some unexpected behaviors. The Boulder Dash fan community has cataloged numerous \emph{dancing fly formations}, groups of flies that form repeating patterns that drift steadily across the cave. Arno Weber began a systematic catalog in 2019, naming and analyzing formations of two to eight flies \cite{r3}. Dustin Bachstein and others extended it from 2022, finding larger formations through systematic computer searches, including the slowest one yet known \cite{r15}. These moving fly patterns are exactly analogous to what Conway's Game of Life calls \emph{gliders}. They are crucial to the demonstration of computational universality in Conway's Game of Life, and correspondingly they form the basis of our construction of Rule 110 in Boulder Dash.

Turning left or right is the whole of a fly's behavior, which places them in a family of systems well known for computing: \emph{turmites}, the two-dimensional Turing machines that turn left or right at each step \cite{r17}. The best known of these is Langton's Ant, which turns left or right according to the color of its current square, recoloring the square as it leaves \cite{r16}. Gajardo, Moreira and Goles showed that a single Ant can compute any Boolean circuit, thereby simulating one-dimensional cellular automata and Turing machines, so the Ant is universal \cite{r18}. Flies differ in one essential way: they never change the cave. A fly's movement depends only on which neighboring squares are occupied (by walls or by other flies), and so the computation they embody is carried strictly by their motion and encounters with one another.

\subsection*{Hardness versus universality}

Boulder Dash has already been studied as a puzzle. De Biasi showed that deciding whether an $n \times n$ Boulder Dash level is solvable is NP-hard, via a reduction from the Hamiltonian cycle problem on 3-connected cubic planar graphs \cite{r4}. Viglietta independently proved its NP-hardness within a general framework of metatheorems for video games \cite{r5}. Both results are about the player finding a solution: whether there exists some sequence of moves that gets Rockford to the exit with enough diamonds.

Our question is about the cave. If we leave Rockford out entirely, is the cave itself, as a deterministic dynamical system, \emph{computationally universal}? A system is Turing-complete, or universal, if it can simulate any Turing machine. For a system whose state evolves on its own, this means that a suitable initial configuration encodes any program and its input, and that the evolution carries out the computation. Universality is about what the rules can do, which is a separate question from how hard a puzzle is.

Universality has been shown for several games and puzzles. Kaye proved that Minesweeper is NP-complete \cite{r6} and showed that infinite versions of Minesweeper are Turing-complete \cite{r7}. Churchill, Biderman and Herrick embedded a universal Turing machine into a game of Magic: The Gathering \cite{r8}. Both of these results assumed an unbounded playing field, and so does ours. Original Boulder Dash caves had a fixed size of 40 × 22 squares and a time limit of just a few minutes. For our Rule 110 construction, we assume an unbounded cave size and no time limit.

\subsection*{Our result}

We show that the cave rules of Boulder Dash, using just fireflies, butterflies and brick walls on an unbounded grid, are Turing-complete. Our proof embeds the operation of Wolfram's Rule 110, a one-dimensional cellular automaton proved universal by Matthew Cook \cite{r9}, into the Boulder Dash cave. Section~\ref{sec:background} goes over Rule 110 and the related cellular automaton Conway's Game of Life. Section~\ref{sec:rules} lays out the fly rules precisely. Section~\ref{sec:blocks} introduces the building blocks of our construction: gliders, springs, eaters and fiber. Sections~\ref{sec:lattice} and~\ref{sec:cell} build a Rule 110 cell from these elements, and Section~\ref{sec:tiling} tiles the cell into a repeating lattice. Section~\ref{sec:results} reports a simulation of 200 generations of Rule 110 starting from a single input glider, in which all 20,700 cells computed correctly. Sections~\ref{sec:gun} and~\ref{sec:fuse} carry out a high-level computation in Rule 110, implementing its own gliders using the Boulder Dash cave machinery: in this more complex simulation, three Rule 110 gliders collide and build a glider gun. Finally, Section~\ref{sec:univ} formalizes the universality argument.

\section{Background: universality from gliders}\label{sec:background}

\subsection*{Conway's Game of Life}

The Game of Life is a simple two-dimensional cellular automaton on a grid of squares updated once per frame. At the current frame, each square is either alive (``1'' or black) or dead (``0'' or white), and its state at the next frame depends solely on how many of its eight neighbors are alive. A live cell with fewer than two live neighbors dies of loneliness; a live cell with more than three live neighbors dies of overcrowding; a dead cell with exactly three live neighbors becomes a live cell by reproduction; and a live cell with exactly two or three neighbors simply stays alive. Berlekamp, Conway and Guy outlined the computational universality of The Game of Life in \emph{Winning Ways} (1982) \cite{r10}. Their argument rests on \emph{gliders}, small patterns of live cells that propagate across the grid, and on their interactions when they collide. Streams of gliders carry information bits. Collisions that deflect, duplicate, or annihilate gliders act as logic gates, and stable patterns called eaters absorb gliders that are no longer needed. Explicit machines came later: Rendell built a Turing machine in Life in 2000, and Chapman built a universal register machine in 2002 \cite{r11,r12}.

\subsection*{Wolfram's Rule 110}

Rule 110 is an even simpler one-dimensional cellular automaton on a row of cells. Again, each cell is ``1'' or ``0'' in the current row, and all cells are updated at once in the next row. A cell's next value depends only on itself and its two neighbors, written L (left), C (center) and R (right) as follows:

\begin{table}[ht]\centering\small
\begin{tabular}{lcccccccc}
\toprule
\textbf{L C R} & \textbf{111} & \textbf{110} & \textbf{101} & \textbf{100} & \textbf{011} & \textbf{010} & \textbf{001} & \textbf{000} \\
\midrule
next C & 0 & 1 & 1 & 0 & 1 & 1 & 1 & 0 \\
\bottomrule
\end{tabular}
\end{table}

\begin{figure}[!htb]\centering
\includegraphics[width=0.3\linewidth]{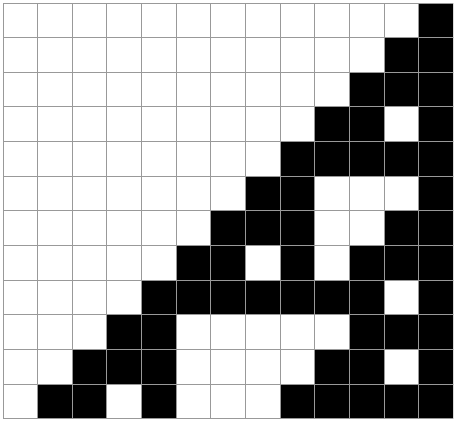}
\caption{The first twelve generations of Rule 110, starting from a single 1, one row per generation with time running downward. Black = 1, white = 0.}
\label{fig:pyramid}
\end{figure}

Reading the eight outcomes in this standard order, we see the binary string ``01101110'', equivalent to 110 in decimal. This is the reason for the name ``Rule 110''. An easy way to remember the rule is: if C or R was 1 in the previous row, then the cell's next value is 1, unless all three were 1. Starting from a row consisting of a single 1, Rule 110 grows a pyramid that spreads left, filled with irregular, interacting patterns (Figure~\ref{fig:pyramid}).

Wolfram conjectured in 1985 that Rule 110 is universal. Cook proved it and published the proof in 2004 \cite{r9}. Like the Game of Life argument, Cook's proof relies on gliders, and he used a repeating background pattern, called the \emph{ether}, that gliders move through, different glider types traveling at distinct speeds (cells per frame). Cook showed that collisions between suitable glider streams can carry out a \emph{cyclic tag system}, a simple rewriting process that can simulate any Turing machine. The initial condition has the periodic ether pattern on the left, a finite central portion encoding the program and its input, and the periodic ether pattern again on the right. Neary and Woods later showed that the simulation needs only polynomial time, which makes predicting the outcome of Rule 110 P-complete \cite{r13}.

\subsection*{Our strategy}

To show the Turing completeness of Boulder Dash, we take the same approach. We first take stock of the firefly and butterfly gliders that can exist in the Boulder Dash cave, and the interactions between gliders and other fly structures. We then use those interactions to build a Boulder Dash cave machine that computes one step of Rule 110. We then copy that machine into a repeating regular lattice analogous to the Rule 110 pyramid. Any Rule 110 computation can thus be run inside a Boulder Dash cave by starting from a suitable input row.

\section{Fly rules}\label{sec:rules}

In our construction of Rule 110, we use a very limited set of Boulder Dash elements: empty space, brick walls, fireflies and butterflies. There are no boulders, no diamonds, no dirt, no amoeba, and no Rockford. Because of this, nothing ever explodes. No elements are ever created or destroyed, and flies interact only by getting in each other's way, according to the following rules (specified by the original game engine as documented by the Boulder Dash community \cite{r2,r14}).

\begin{enumerate}
\item Every fly occupies one square and faces up, right, down or left.
\item Once per frame, the cave is scanned in reading order: rows from top to bottom, and each row from left to right.
\item When the scan reaches a fly that has not yet acted this frame, the fly acts once. A \textbf{firefly} turns left and moves if the square to its left is empty; otherwise, it moves straight ahead if that square is empty; otherwise, it turns right and stays where it is. A \textbf{butterfly} does the same, but with left and right swapped.
\item Walls and other flies block a move. A fly that moves to a square further along in the scan (right, or down) is marked ``moved already'' so that the scan does not move it a second time in the same frame.
\end{enumerate}

Two notable things follow from these rules, and both matter crucially for the rest of the paper. First, a lone fly next to a wall follows that wall forever, at one square per frame, and this is the fastest that anything in the cave can move. Second, the scan order breaks the symmetry between directions (left vs. right, and up vs. down). A right-moving glider won't necessarily have a mirror image that moves leftward. This is why the glider inventory in Section~\ref{sec:blocks} is asymmetric.

We wrote our own simulator for these rules and checked it frame by frame against a full Boulder Dash engine, and against the original Atari 8-bit game. All results below use only these four rules.

\section{Building blocks}\label{sec:blocks}

We need only five kinds of objects: lone flies oscillating in place, gliders, springs, eaters, and fiber (flies moving along walls). We found the patterns we required by exhaustive computer search over small configurations of flies and walls, followed by searches over their pairwise collisions.

\subsection*{Lone flies}

A single fly in open space circles a 2 × 2 loop forever: a \emph{spinner} (Figure~\ref{fig:periods}a, b).

\subsection*{Still oscillators}

\begin{figure}[p]\centering
\includegraphics[width=1.0\linewidth]{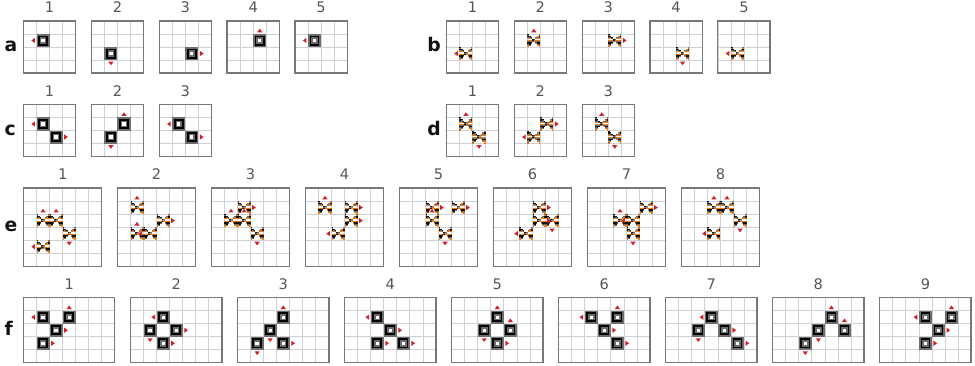}
\caption{Six repeating fly patterns, shown frame by frame through over one complete period; the pattern returns to its starting shape in the last panel. A red arrowhead marks the direction each fly is facing. (a) A lone firefly spinner circling counterclockwise in place with period 4. (b) A lone butterfly spinner circling clockwise in place with period 4. (c) A flasher firefly pair that block each other and turn in place with period 2. (d) A butterfly flasher, also with period 2. (e) A ``Y'' glider of four butterflies, used as the ``signal'' glider in our construction: after its 7-frame period it has moved 1 square right and 1 up. (f) An ``X$_{>}$'' glider of four fireflies, used as our ``token'' glider: after its 8-frame period it has moved 2 squares right.}
\label{fig:periods}
\end{figure}

Some small groups of flies stay in place forever, cycling with period 2 or 4. The simplest of these is a \emph{flasher}, a pair of flies that mutually block each other's moves and turn in place every frame (Figure~\ref{fig:periods}c, d). Still oscillators are the raw material of springs and eaters.

\begin{figure}[p]\centering
\includegraphics[width=0.75\linewidth]{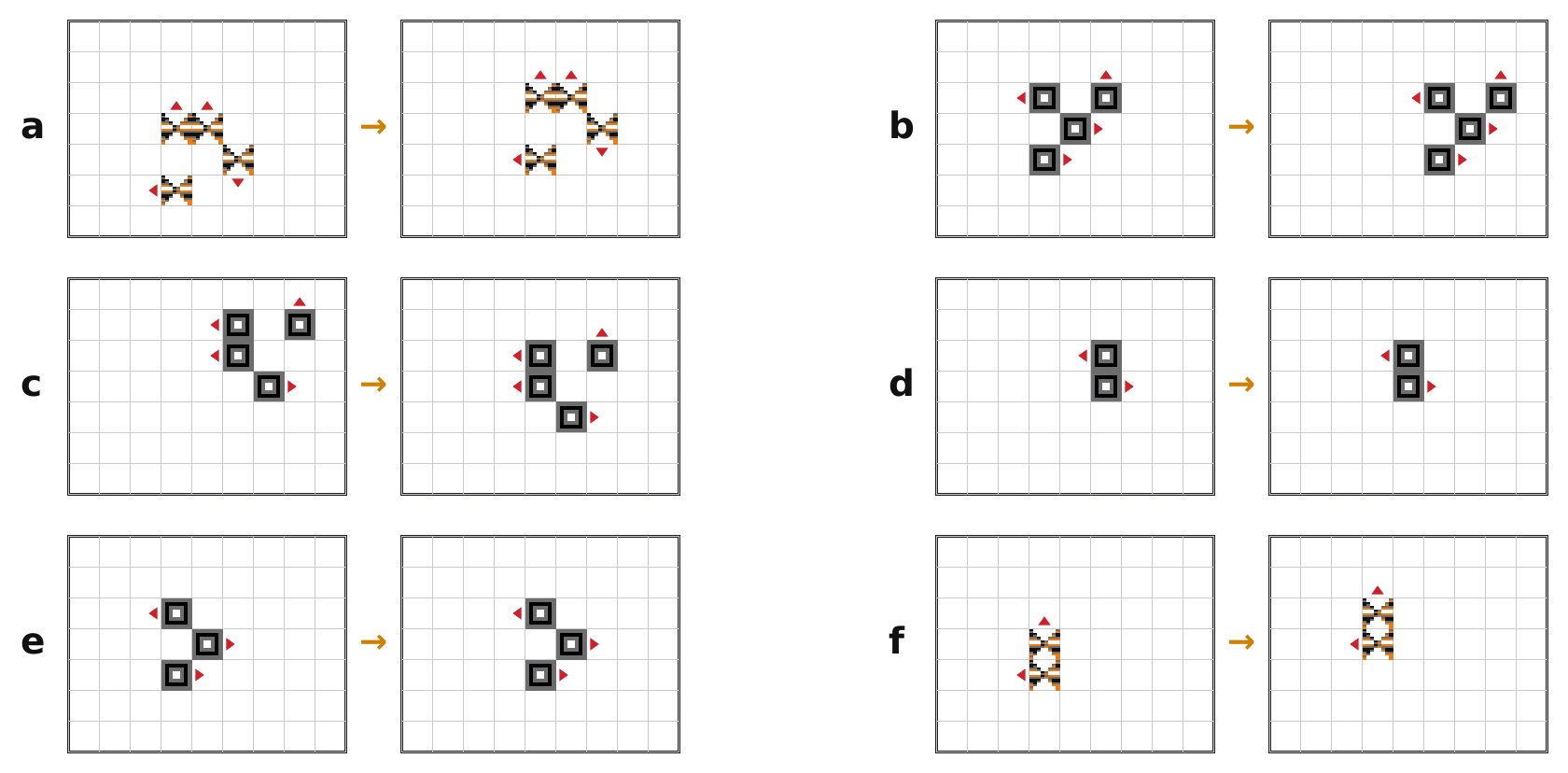}
\caption{Six fly gliders, each shown at one moment and again one period later; red arrowheads mark the direction each fly faces. (a) Y, the ``signal'' glider: 4 butterflies with period of 7 frames, moving 1 square right and 1 up. (b) X$_{>}$, the ``token'' glider: 4 fireflies with period 8, moving 2 squares right. (c) X$_{<}$, the ``deflected token'': 4 fireflies, period 7, moving 1 square left and 1 down. (d) FF, a ``helper'': 2 fireflies, period 5, moving 1 square left. (e) FFF, another ``helper'': 3 fireflies, period 7, moving 1 square right. (f) BB, another ``helper'': 2 butterflies, period 5, moving 1 square up.}
\label{fig:gliders}
\end{figure}
\begin{figure}[!htb]\centering
\includegraphics[width=1.0\linewidth]{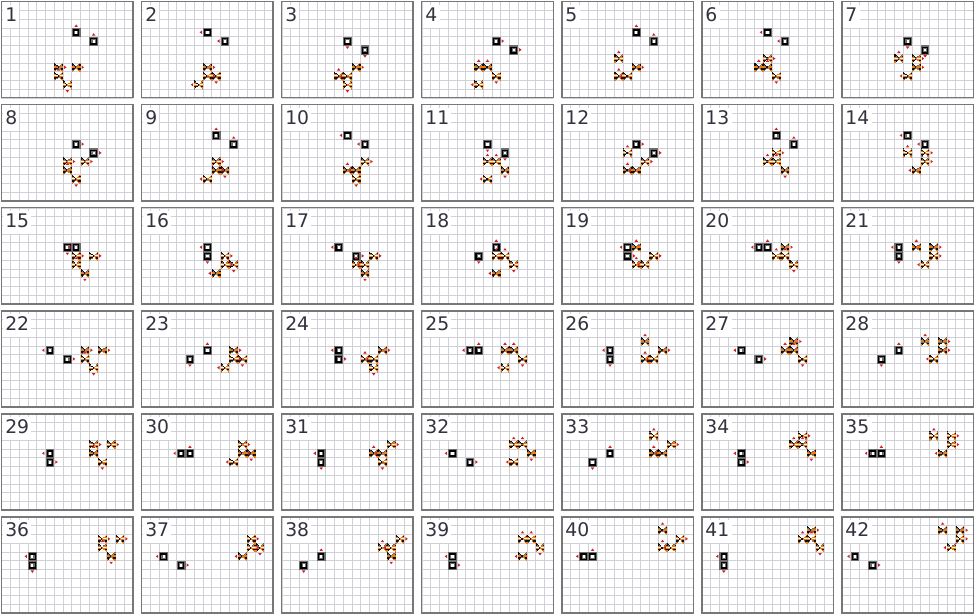}
\caption{Frame-by-frame illustration of an interaction between gliders: a signal glider Y of four butterflies (orange) brushes the first trigger spring (black) of the TL chain. Shown are 42 consecutive frames, one row per 7-frame period of the Y glider. The Y glider has the same shape in all frames of a column. Red arrowheads mark the direction each fly faces. The spring is a flasher of two fireflies (black) circling each other in place. In the top rows, the Y glider approaches from below; in the middle rows (frames 15 to 28) it brushes against the spring and knocks its two fireflies loose. From frame 29 the two fireflies travel left together as an FF ``helper'' glider, while the butterfly glider carries on unimpacted, moving steadily upward.}
\label{fig:spring}
\end{figure}
\subsection*{Gliders}

A \emph{glider} is a pattern of flies that propagates across the cave, returning to the same pattern every fixed number of frames. Our Rule 110 construction uses six kinds of gliders (Figure~\ref{fig:gliders}). They match formations cataloged by Weber, Bachstein and the Boulder Dash community \cite{r3,r15} (names given in table). Crucially, we leverage the ways gliders interact with each other and with stationary flies and walls.

\begin{table}[ht]\centering\small
\begin{tabular}{l p{0.14\linewidth} c p{0.14\linewidth} p{0.2\linewidth} p{0.13\linewidth}}
\toprule
\textbf{Glider} & \textbf{Flies} & \textbf{Period (frames)} & \textbf{Displacement per period} & \textbf{Role in the cell} & \textbf{Community name (tentative) \cite{r3}} \\
\midrule
Y & 4 butterflies & 7 & 1 right, 1 up & Signal (the 1-bit); veto & Crawling-B4 \\
X$_{>}$ & 4 fireflies & 8 & 2 right & Token & Fright-4 \\
X$_{<}$ & 4 fireflies & 7 & 1 left, 1 down & Deflected token & Crawling-F4 \\
FF & 2 fireflies & 5 & 1 left & Helper & FnF \\
FFF & 3 fireflies & 7 & 1 right & Helper & Fright-3 \\
BB & 2 butterflies & 5 & 1 up & Helper & BnB \\
\bottomrule
\end{tabular}
\end{table}

\pagebreak
The signal glider Y carries information between cells. Its key property is \textbf{transparency}: when a Y meets a token X$_{>}$ head-on at the right phase, the X$_{>}$ is knocked onto the down-left course X$_{<}$, while the Y continues unchanged along its original path. This means a signal can test, or \emph{control}, a token without being used up.

\subsection*{Springs}

A \emph{spring} is a pair of still fly oscillators placed so that a glider arriving on a particular path triggers it. The pair is rearranged into new gliders. We use three kinds of spring:

\begin{itemize}
\item \textbf{Trigger spring:} a Y glider passes through and continues on exactly its original path, while the spring releases an FF helper glider (Figure~\ref{fig:spring}). Further springs turn FF into FF + FFF, and FFF into FF + X$_{>}$. A chain of three springs thereby transduces ``a signal went by'' into ``a token now exists'', without disturbing the signal.
\item \textbf{Reflector:} An X$_{<}$ is turned back into an X$_{>}$.
\item \textbf{Output spring:} an X$_{>}$ is turned into a Y. If a Y passes through an output spring that has already fired, it is re-emitted unchanged, so that two output springs on one path act as a logical OR.
\end{itemize}

\subsection*{Eaters}

An \emph{eater} is a still fly structure that absorbs a glider and remains stationary, ending up as leftover debris that stays in one place. Every glider that has finished its job (helpers, deflected tokens, a signal after its last use) is directed into an eater, so that no stray glider ever leaves a cell to cause havoc elsewhere.

\subsection*{Fiber}

When a single fly is next to a wall, it runs along the wall at one square per frame, keeping the wall on its left (firefly) or right (butterfly). We call this a \emph{runner}. It is about four times faster than any glider. We use a runner fly on a wall as a \emph{fiber} for fast communication. A wall laid along any route can transform a glider colliding at one end, into a glider emerging from the other end after a delay set by the wall's length.

\subsection*{A speed limit, and how fiber escapes it}

Gliders are slow, and no combination of gliders can make up the lost time. Picture a straight line across the cave, slanted so that it shifts 0.75 squares to the right for every square down, and sliding steadily to the right at a quarter square per frame. For any glider, let $f = x - 0.75\,y - t/4$ be its distance to the right of this line, where $x$ is position along the rightward axis of the cave, $y$ is position along the downward axis, and $t$ is time in cave frames. Y and X$_{>}$ keep exact pace with the line, so their $f$ never changes: for example, one period of Y moves it 1 square right and 1 up in 7 frames, so $f$ changes by $1 + 0.75 - 7/4 = 0$. Our other four gliders all fall behind the line, so their $f$ decreases, and we found no spring that pushes a glider ahead of it. A glider can therefore reach only structures and gliders at its own level of $f$ or below: information flows ``downhill'' in $f$. Each test a token passes costs it some $f$, and a design must leave room for everything it loses. This constraint, more than the logic itself, set the size of our first designs.

\begin{figure}[H]\centering
\includegraphics[width=1.0\linewidth]{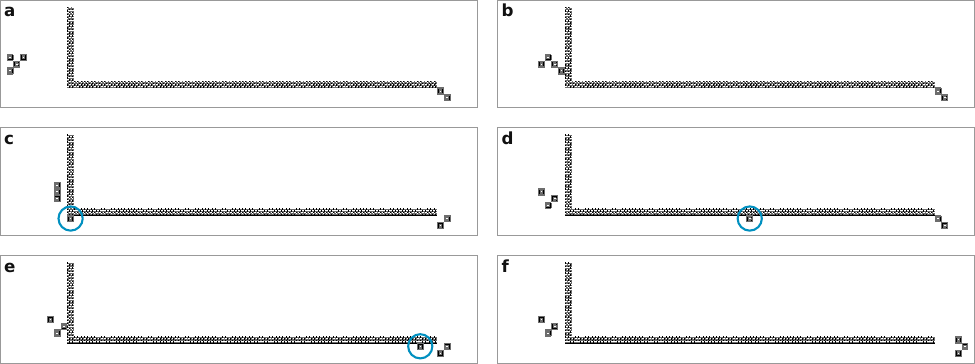}
\caption{The fiber gadget, a path used in the cell when all three inputs are 1 (L = C = R = 1). The runner FLY is circled. (a) At frame 844, TL (token\_left), a token X$_{>}$ glider of four fireflies, moves toward the fiber wall. (b) At frame 866, TL reaches the wall. (c) At frame 875, one firefly peels off as a runner, and the other three stay stuck oscillating at the wall. (d) At frame 902, the fly runs along the wall at one square per frame. (e) At frame 927 it reaches the flasher waiting at far end, rearranging into an FFF glider. (f) At frame 950 the FFF glider sets off toward the veto springs.}
\label{fig:fiber}
\end{figure}

A lone fly can be fast. This gets around the constraint. A runner fly moving rightward along a wall gains 0.75 units of $f$ per frame. The \textbf{fiber gadget} uses this. A token X$_{>}$ glider runs into the side of a wall, and one firefly peels off as a runner, leaving three flies stuck oscillating at the wall. The runner fly follows the wall down a short leg, then right along a long arm. At the far end of the wall, a waiting flasher turns the runner back into an FFF glider (Figure~\ref{fig:fiber}). By choosing the two leg lengths, the fiber gadget delivers a glider at any desired $f$ and phase. It works for every wall length we tried and for both flasher phases. Instead of a speedup, fiber can also implement a delay. A variant of the fiber gadget replaces the long arm of wall with a staircase of wall squares running down and to the left: the runner zig-zags down these steps and gives up $f$ instead of gaining it, thus a fiber gadget can also bring a token down to a desired lower level of $f$ within just a small space.

\section{Rule 110 as a lattice of cells}\label{sec:lattice}

We lay out the space-time history of Rule 110 in the plane of the cave. Each pair (generation i, position k) gets its own copy of one fixed machine, the \textbf{cell}. Cells of the same generation sit side by side; each generation is laid out in a row beyond the previous one. One cell's output glider travels on to become an input to three contiguous cells of the next generation. Thus, the whole computation unrolls across the cave, touching each cell once in turn.

\subsection*{Signal gliders}

A ``1'' is a signal glider Y on a fixed path at a fixed time; a ``0'' is simply the absence of that glider. Nothing else carries information between cells. One signal glider leaves each cell whose value is ``1'', and it travels up and to the right on a straight lane. Along that path it visits three cells of the next generation in turn, serving first as the R (``right'') input of one cell, then the C (``center'') input of the next, and finally the L (``left'') input of the third. Each role uses a distinct trigger spring or a transparent test, and the glider survives all three roles unchanged; only after its last use is it directed into an eater, where it ends its journey and becomes a stationary fly pattern.

This single-rail design needs no explicit 0-signals, and no fan-out to duplicate a signal: one glider is simply read three times.

\subsection*{Decomposing the rule}

Rule 110 states that a cell's next value is 1 exactly when C and/or R is 1, unless all three are 1. In our construction, we split this into two disjoint ways for the output to fire a ``1'':

\begin{itemize}
\item \textbf{C and not R:} the C input glider creates a token TC (token\_center), which fires the output glider unless the R input glider is present to knock it aside.
\item \textbf{R and not (L and C):} the R input glider creates a token TR (token\_right), which fires the output glider unless a \emph{veto} stops it. The veto exists only when L, C and R are all present.
\end{itemize}

The veto is built from a third token, TL (token\_left), made by the L input glider. TL must survive two tests: it is knocked aside first by C and then again by R. Only a TL that has been knocked aside both times becomes the veto. Every test is a transparent collision between an input signal glider and a token glider, so the signals themselves are never consumed.

\subsection*{Timing}

In the lattice, the three input gliders of every cell arrive at fixed times relative to one another, and along fixed paths. Accordingly, a cell's output glider must also leave at a fixed time and position, no matter which of the eight possible input cases is in effect, so that it arrives correctly at cells in the next generation. In our construction, the cell has two possible routes to the output: it can go through TC or through TR. Two corresponding output springs steer TC or TR onto the same final path at the same time, thus acting as a logical OR.

\begin{figure}[!htb]\centering
\includegraphics[width=1.0\linewidth]{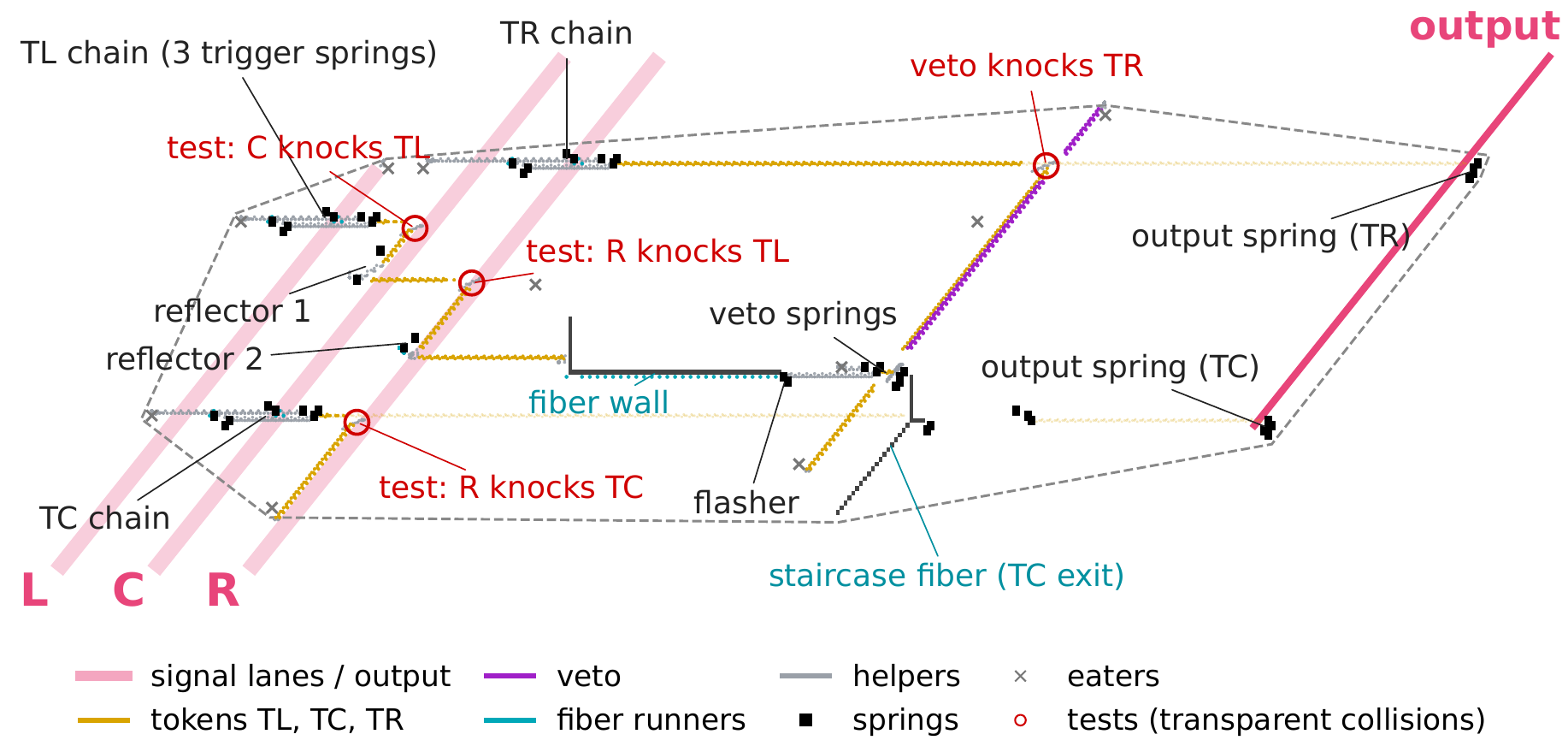}
\caption{One cell of Rule 110, with each component labeled, illustrating the case L = C = R = 1. Glider paths shown as solid tracks. In this input case, TL survives both tests, the fiber fires and the veto knocks TR aside. Faint yellow tracks: TC's route to the output in the input case 0 1 0 and TR's route in the input case 0 0 1. Vertical scale exaggerated 1.25×.}
\label{fig:cell}
\end{figure}
\section{The cell}\label{sec:cell}

One cell is 60 flies and 98 squares of brick wall, spread over 343 × 83 squares (Figure~\ref{fig:cell}). Its parts, in the order a signal meets them:

\begin{table}[ht]\centering\small
\begin{tabular}{p{0.17\linewidth} p{0.2\linewidth} p{0.53\linewidth}}
\toprule
\textbf{Part} & \textbf{Count} & \textbf{What it does} \\
\midrule
Input lanes L, C, R & 3 & Straight up-rightward paths of the three input signal Y gliders \\
Token chains & 3 × 3 springs & Transduce each passing signal into a token X$_{>}$: TL from L, TC from C, TR from R \\
Test points & 4 & Transparent collisions: C tests TL, R tests TL, R tests TC, veto tests TR \\
Reflectors & 2 & Send TL back rightward after each test \\
Fiber & 66 wall squares, 1 flasher & Speeds TL, as a lone runner, from the second test to the veto springs \\
Veto springs & 2 & Turn the fiber's glider into the veto signal \\
Staircase fiber & 32 wall squares, 1 flasher, 1 spring & Delays TC down to TR's level of $f$, so that both routes end on the same path \\
Output springs & 2 & Turn the arriving token into the output signal; acting as a logical OR \\
Eaters & 10 & Absorb helpers, tokens, and the veto after use, and the L input signal at the end of its journey \\
\bottomrule
\end{tabular}
\end{table}

All times below are in frames, measured from the moment the L input passes its first spring.

\subsection*{Inputs and tokens}

The three input signal gliders arrive on parallel lanes 25 squares apart (measured across the lanes), within a few frames of each other. Each input brushes past a chain of three trigger springs and continues along its path unchanged. In each chain, the first spring fires at frame 20 and releases a leftward FF helper; this sets off the second spring at frame 91, releasing a rightward FFF; the FFF sets off the third at frame 223, which releases the token. TL and TC are created in this manner next to their own lanes. TR's spring chain sits 92 signal glider periods further along the R lane, so TR is made about 640 frames later, which gives us time to build the veto. Helpers fly off into eaters when they are done with their work.

\subsection*{The C-and-not-R route: TC}

TC heads right and crosses the R lane at frame 279. If R is present, the collision knocks TC down-leftward into an eater. If R is absent, TC flies on into the staircase fiber, where a runner zig-zags down its 19 steps, a flasher turns it back into an FFF glider, a spring turns that into a token, and an output spring turns the token into the output signal at frame 1,426. The staircase is there to decrease $f$: TC starts at a higher level of $f$ than TR, and both routes must result in the same output glider.

\subsection*{The veto: TL, two tests, and the fiber}

TL heads right and crosses the C lane at frame 283. If C is absent, TL flies straight into an eater, and the cell can no longer produce a veto. If C is present, TL is knocked down-leftward. A reflector turns it rightward again, onto a course that crosses the R lane at frame 483. If R is absent there, TL flies straight into an eater. If R is present, TL is knocked down-leftward a second time and a second reflector turns it rightward once more.

TL has now survived both tests: L, C and R are all 1, and the output must be suppressed. TL runs into the side of the fiber wall at about frame 870. One firefly peels off, races a few squares downward, then 54 squares rightward along the wall's arm, one square per frame. At the end of the arm, a flasher turns it into an FFF glider. A spring turns the FFF into a token, and an output spring turns the token into a signal glider: the \textbf{veto}. The veto flies up-rightward and meets TR at frame 1,323, knocking it aside into an eater. The veto then flies into its own eater.

The fiber is what makes the cell fast. Each test lowers $f$, the quantity from Section~\ref{sec:blocks}, so after two tests TL sits well below TR, and we found no glider reaction that can lift it back. The runner's path along the arm restores exactly the $f$ that is needed. Before using fiber, the veto needed a long glider detour and the cell's output fired after more than 9,000 frames, compared to 1,797 in our ultimate fiber-enabled cell.

\subsection*{The R-and-not-(L and C) route: TR}

TR flies right. Unless the veto has knocked it aside, it reaches the second output spring, which fires at frame 1,797.

\subsection*{The output}

The two output springs sit along one path. A signal launched by the first spring passes straight through the second spring, which re-emits it unchanged. Whichever route fires, the output leaves the cell on the same path and in the same phase, ready to serve as the R, C and L input of three cells of the next generation. At most one route can fire, because whenever R is present, TC gets knocked aside.

\subsection*{Verification}

We simulated the cell in all eight input cases. In each case, the output glider appeared exactly when Rule 110 gives 1 and never otherwise. In every case, all helpers, spent tokens and the veto ended at eaters; the springs and eaters that were not needed remained as still debris, and no glider ever left the cell except the inputs and the output on their appointed lanes.

\section{Tiling the plane with cells}\label{sec:tiling}

Each cell $(i,k)$ at position k in generation i (both counted from 1), is an exact copy of the base cell $(1,1)$, shifted in space and time by $(k{-}1)\mathbf{H} + (i{-}1)\mathbf{V}$, where

\begin{itemize}
\item \textbf{H} = (1,403 frames; 186 squares right, 161 up) separates neighbors in one generation, and
\item \textbf{V} = (3,047 frames; 492 squares right, 238 up) separates successive generations.
\end{itemize}

\begin{figure}[!htb]\centering
\includegraphics[width=1.0\linewidth]{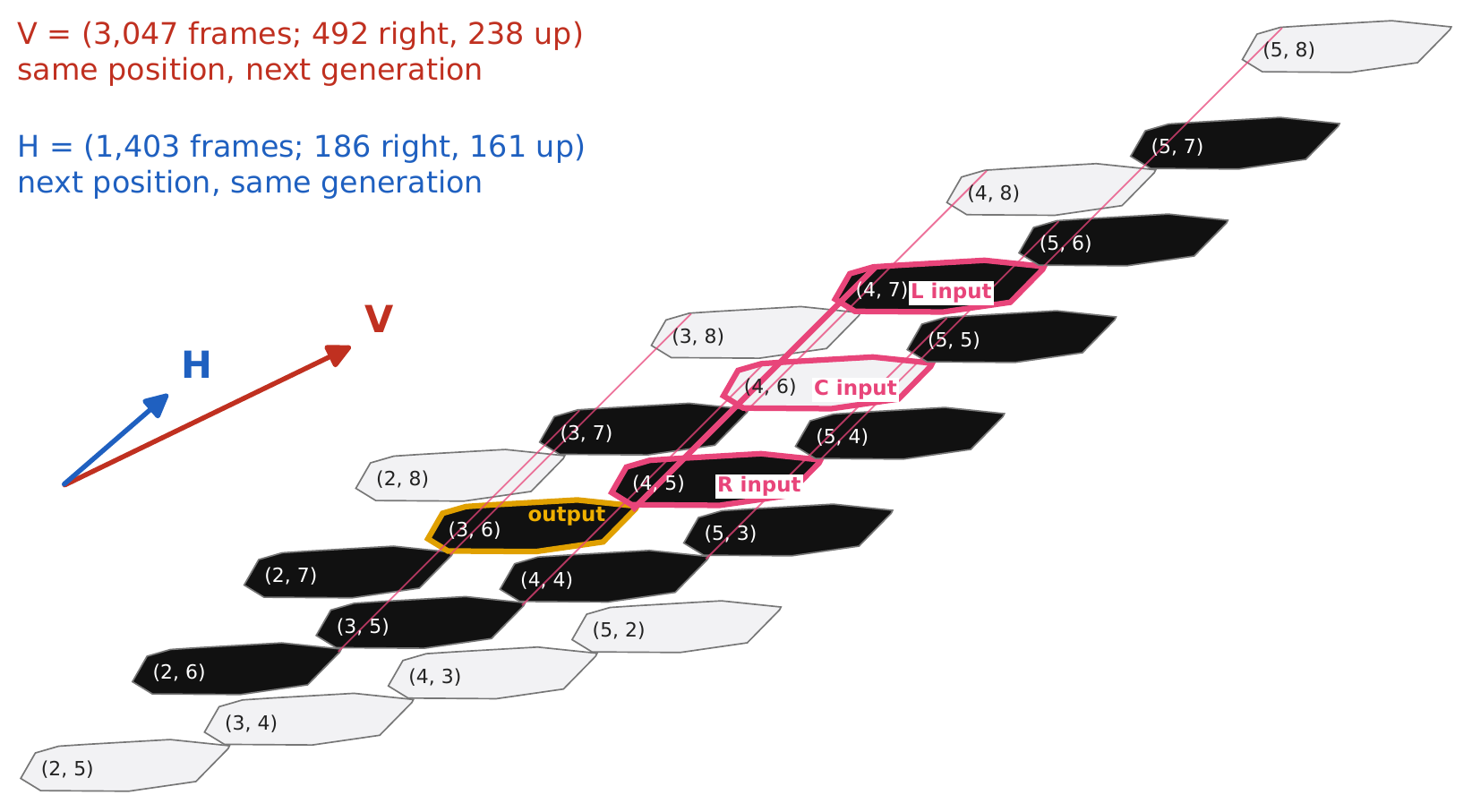}
\caption{The lattice: each cell's output lane feeds three cells of the next generation as their R, C and L inputs in turn. Shown are cells (i, k) of generations 2 to 5 grown from a single 1 in generation 1, each cell drawn as black for ``1'' or white for ``0''. The output lane of cell (3, 6), in bold, passes through cells (4, 5), (4, 6) and (4, 7), as their R, C and L input respectively; thin lines are the other output lanes. Top left: the lattice vectors H and V.}
\label{fig:lattice}
\end{figure}

Cell $(i,k)$ reads its L, C and R inputs from the outputs of cells $(i{-}1,k{-}1)$, $(i{-}1,k)$ and $(i{-}1,k{+}1)$. Its own output glider therefore passes successively through cell $(i{+}1,k{-}1)$ as its R input, cell $(i{+}1,k)$ as its C input and cell $(i{+}1,k{+}1)$ as its L input. After that, this last cell's eater absorbs the glider and converts it to a stationary fly pattern (Figure~\ref{fig:lattice}).

Three conditions fix H and V.

\begin{enumerate}
\item \textbf{Lanes line up.} The output path of every cell must coincide, glider for glider, with the input lanes of its three successors. We obtain both vectors from the base cell, up to an integer number of signal periods along the lane direction: shifting a whole cell along its lanes by one period of Y moves it by 7 frames, 1 square right and 1 up, without changing which gliders meet. We used 201 such periods for H and 78 for V.
\item \textbf{Nothing collides.} No fly or wall of one cell may touch a glider path or structure of any other cell, and no glider of one cell may collide with a glider of another cell. Cells are long and thin, about 340 × 80 squares, so neighbors interleave like staggered bricks. With lanes only 25 squares apart, every cell structure must sit between its neighbors' lanes, and every glider that crosses a lane must do so when the lane is empty.
\item \textbf{Order in time.} Each cell must receive all three of its inputs and finish computing, before the next generation needs its output. The output fires 1,797 frames after the cell's inputs arrive, well within one generation's 3,047 frames.
\end{enumerate}

We checked conditions 2 and 3 by verifying that no two cells' structures overlap, that no cell's gliders come near another cell's structures or gliders in space and time, and by simulating finite pieces of the lattice in full. Because the lattice is periodic, a cell can only ever meet the same few neighbors at the same relative positions and times; checking those combinations covers every cell of the infinite lattice.

Cells whose three inputs are all ``0'' receive no input gliders and never act. A computation that starts from finitely many ``1'' inputs only ever involves the downstream cells of its future ``light cone'', and the rest of the lattice can be omitted without changing anything.

\section{Results: 200 generations from one glider}\label{sec:results}

\begin{figure}[!b]\centering
\includegraphics[width=1.0\linewidth]{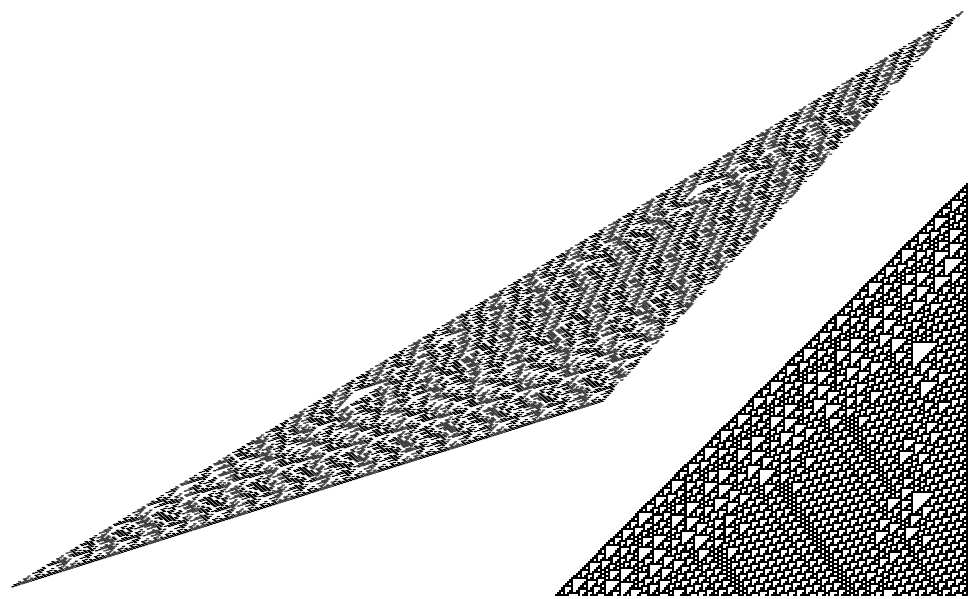}
\caption{The Rule 110 Boulder Dash cave lattice at the end of the 200-generation run starting from a single input ``1'': the 20,700 cells (vertical scale exaggerated 1.25×), colored according to the value read from the cave: black = 1, white = 0. Inset (lower right): Rule 110 starting from a single ``1'', computed directly and arranged as the usual Rule 110 pyramid, one square per cell and one row per generation, with time running downward: the values read from the cave are identical to this, cell for cell. The cave lattice appears sheared relative to the standard Rule 110 pyramid, because the cells are long and thin, and they sit where the construction dictates: each cell's neighbor in the same generation is displaced by vector H = (186 rightward, 161 upward), and its successor in the next generation by vector V = (492 right, 238 up). Both the columns rightward along a row and the successive generations in time are thus upward and rightward in the cave.}
\label{fig:latticefinal}
\end{figure}

We built the lattice for 200 generations of Rule 110, and seeded it with one signal glider: the output of a single ``1'' cell in the first generation. Everything else in the cave was stationary at the start: all the springs, eaters and walls of the 20,700 cells that make up the future light cone of that initial ``1''. After running the full 200-generation simulation, all 20,700 cells gave exactly the right value Rule 110 predicts: 11,714 ones and 8,986 zeros (Figure~\ref{fig:latticefinal}).

\begin{table}[ht]\centering\small
\begin{tabular}{ll}
\toprule
\textbf{Quantity} & \textbf{Value} \\
\midrule
Generations & 200 \\
Cells (the future light cone of the starting ``1'') & 20,700 \\
Cells giving 1 / 0 & 11,714 / 8,986 \\
Cells that disagreed with Rule 110 & 0 \\
Flies and wall squares per cell & 60 / 98 \\
Frames per generation & 3,047 \\
Frames from the first input to the last output & 614,360 \\
\bottomrule
\end{tabular}
\end{table}

We read each cell's value directly from the cave: a cell is ``1'' if its output glider was present, square for square, on its output path 150 frames after the output spring's firing time, and ``0'' if that path was empty. We never observed anything else but these two outcomes.

To decrease the computational cost of the run, we also tested a version of the simulator that placed each cell's structures ``just in time'', 1,600 frames before an input glider could reach them, and also removed cells after they had computed, 6,500 frames after their output time. These optimizations make the simulation cheaper without changing its outcome. As an independent check, we compared optimized runs to corresponding unoptimized runs that had every structure present from the first frame to the last frame, and we found them to give identical results, with every cell correct. Figure~\ref{fig:latticefinal} shows the cave at the end of the 200-generation run starting from a single ``1'' input cell. A video illustrating the mechanism of the Rule 110 Boulder Dash cave cell accompanies this paper (\url{https://youtu.be/HRq1BEgVNGo}); its first part shows this 200-generation run, from the single ``1'' input glider to the completed pattern, and the second part of the video shows the more complex Rule 110 glider-gun run described below in Section~\ref{sec:gun}.

\section{Rule 110 gliders in the cave: a glider gun}\label{sec:gun}

Section~\ref{sec:results} grew the Rule 110 pyramid starting from a single ``1'' input. Universal computation in Rule 110, however, is not done starting from just a ``1'': it is done using Rule 110's own gliders, traveling and interacting within a repeating ``ether'' pattern \cite{r9}. Our second run demonstrates this machinery working inside the Boulder Dash cave.

\subsection*{The input row}

The ``ether'' of Rule 110 is the repeating pattern 11111000100110, which reproduces itself every 7 generations of the computation. Gliders are localized disturbances within the ether. Martínez, McIntosh, Seck Tuoh Mora and Chapa Vergara, systematizing the varieties and phases of Rule 110 gliders, showed a combination of three gliders that build a \emph{glider gun} when they collide: in their notation these are written D$_{1}$(C, f$_{3\_1}$), C$_{1}$(A, f$_{1\_1}$) and $\bar{\text{E}}$(B, f$_{1\_1}$), abbreviated D1, C1 and $\bar{\text{E}}$ below \cite{r19}. In their paper they separated the three gliders by one copy of the ether each. In our demonstration, we space them further apart, so that their approach takes some time and is easier to follow. Spacing cannot be chosen freely, because the outcome of a collision depends on the gliders' precise relative phases. We searched among all possible spacings of one to six ether units between successive gliders, and found that only the original spacing (1+1), or a specific expanded spacing (4+5), (i.e. D1, followed by four ether copies, followed by C1, followed by five ether copies, followed by $\bar{\text{E}}$) still builds a glider gun. Including padding at the left and right sides, our complete input row is 41 copies of the ether, D1, four copies, C1, five copies, $\bar{\text{E}}$ and 46 copies: 1,399 cells in all.

\subsection*{What happens}

\begin{figure}[!htb]\centering
\includegraphics[width=0.62\linewidth]{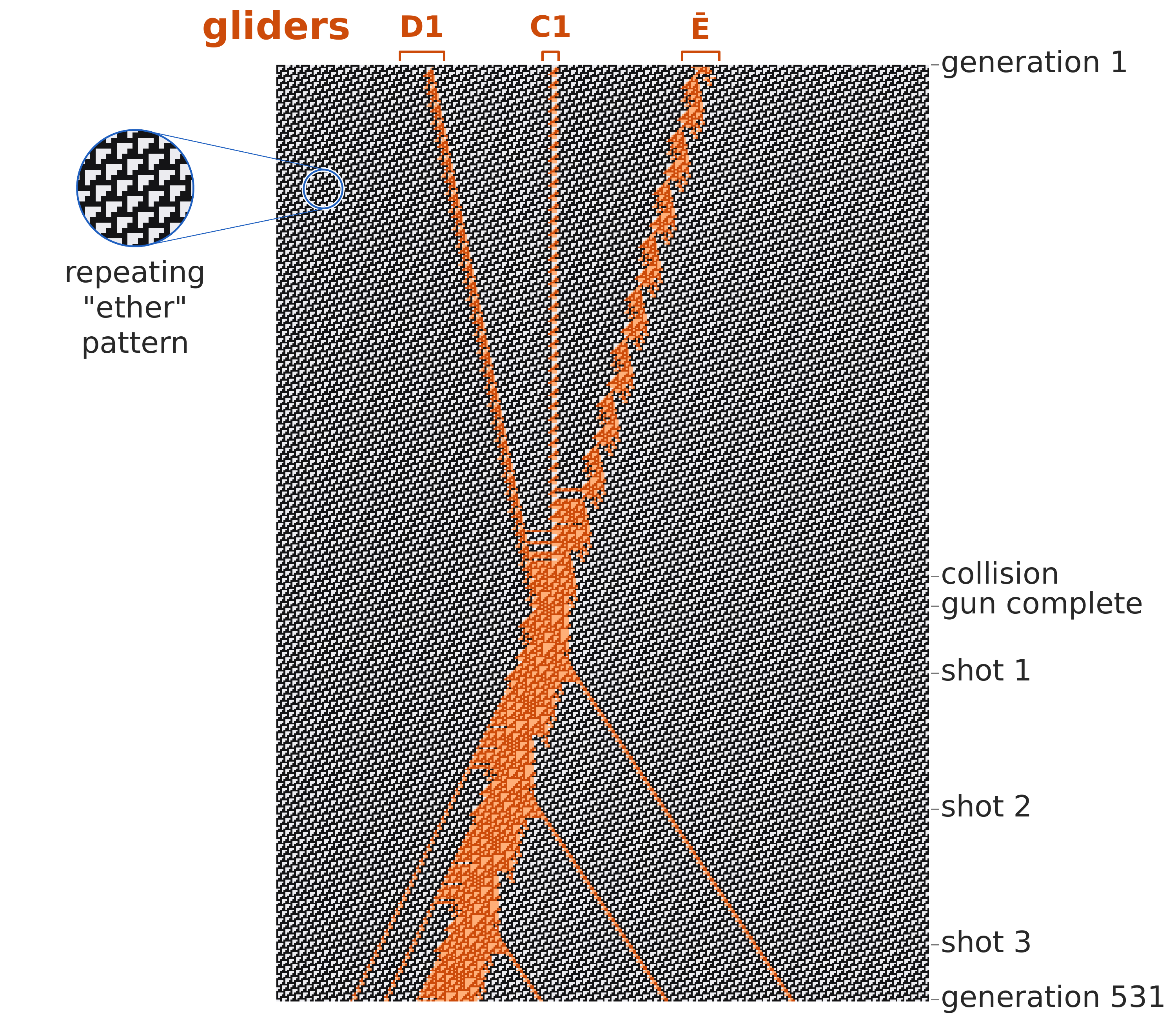}
\caption{The glider-gun run in Rule 110, starting from the cave run's input row. The full run is 699 generations; shown are generations 1 to 531, which include the collision, the gun and its first three shots to the right. The circle shows a patch of the repeating background, the ``ether'', shown in the inset at left magnified three times. ``1'' cells are black, ``0'' cells are white, and cells differing from the ether pattern are tinted orange, marking the gliders.}
\label{fig:gun}
\end{figure}

As in Section~\ref{sec:results}, only cells downstream of the input row are simulated: generation $i$ consists of the cells from position $i$ to position $1,400 - i$, with the complete simulation forming a triangle of 699 generations and 488,601 total cells. Rule 110 unfolds as follows (Figure~\ref{fig:gun}). D1 drifts slowly to the right, C1 stays in place and $\bar{\text{E}}$ moves to the left. The three gliders meet at about generation 291. By generation 308 the chaos of the collision has settled into a glider gun: a structure that repeats itself every 77 generations, shifting 20 cells to the left each period, and in each period firing gliders to the left and to the right. Its first three shots to the right leave the gun at about generations 346, 423 and 500.

\section{A self-triggering input row}\label{sec:fuse}

Generation 1 of the lattice is given, rather than computed. For every ``1'' of the input row, the simulation places a signal glider on that position's output path at the moment a cell there would have computed it. Because each cell in one generation computes at a successively later time, these moments differ from cell to cell. Input cell $k$ must fire 1,403 frames after input cell $k{-}1$ (the time component of the $\mathbf{H}$ vector), and each of its output signals must arrive at the next generation frame-exactly; shifting a single input by even a few frames would be enough to cause downstream cells to compute wrongly. In order to construct the whole computation as a cave that is set up once and then left to run, the input row needs cells that fire at precisely the right succession of times. We thus need a slightly more complicated kind of input cell with a timing mechanism.

\subsection*{Input cells and the fuse}

\begin{figure}[!b]\centering
\includegraphics[width=0.95\linewidth]{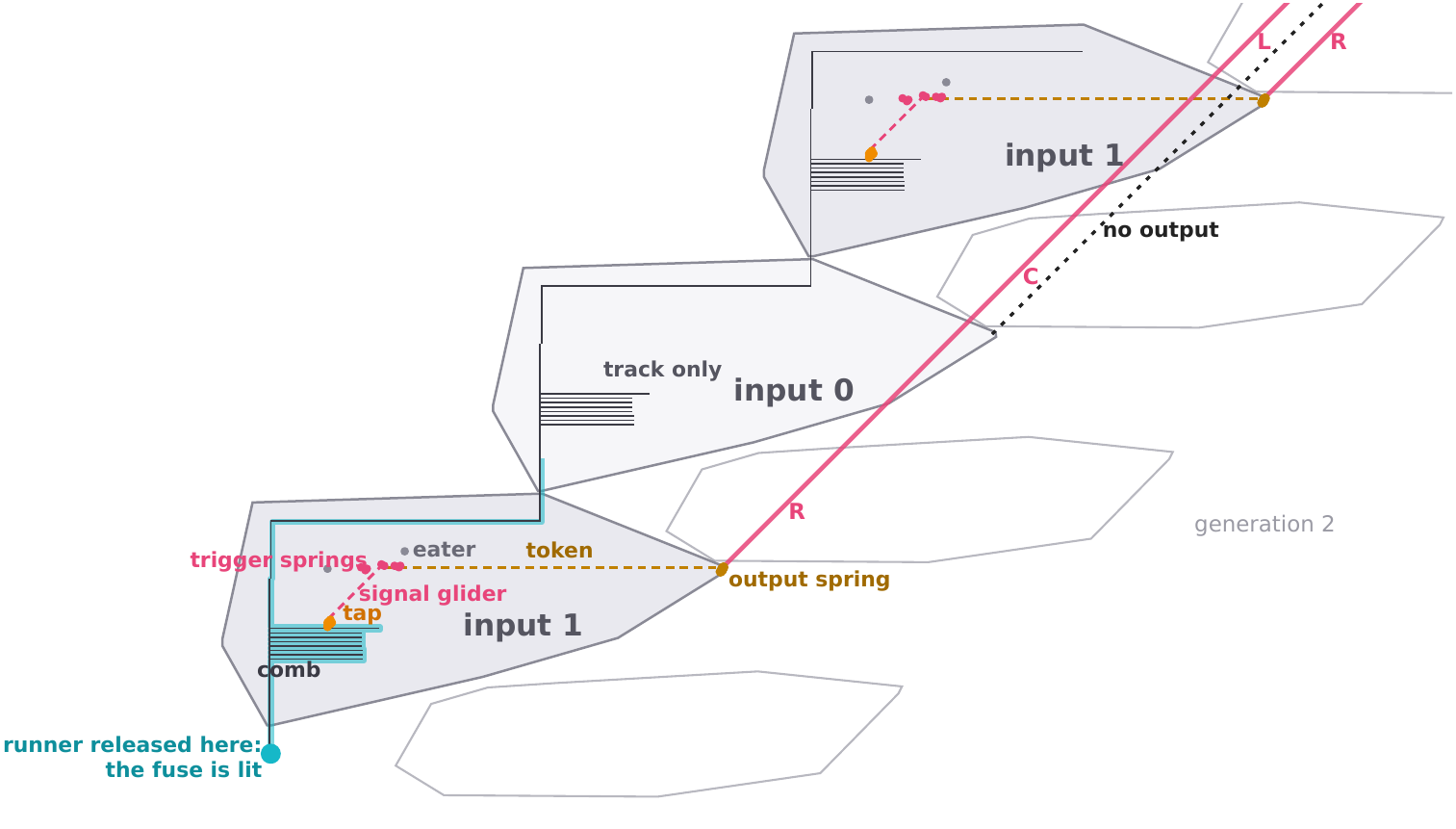}
\caption{The fuse mechanism: the first three cells of an input row starting ``1, 0, 1''. The outlines of nearby cells of generation 2 are also shown. Every input cell holds the same wall track (spine, comb and ceiling). Cyan: the runner fly's path through the first input cell, from its release at the foot of the spine, out and back along each finger of the comb, and continuing on along the ceiling to the next input cell, 1,403 frames in all. In a ``1'' cell, the runner brushes a tap spring (orange), which launches a signal glider (pink, dashed) toward the trigger springs; these build a token (dashed line) that sets off to the output spring. Pink: the output gliders of the two ``1'' cells, each setting off from there to three successive cells of generation 2 as their R, C and L input. The ``0'' cell contains no tap or springs, and generates no output glider (black dotted line).}
\label{fig:fuse}
\end{figure}

An input cell occupies the space of the ordinary cell it replaces, and has some additional machinery that ordinary cells lack (Figure~\ref{fig:fuse}). A track of brick wall runs through every input cell: a vertical wall (the \emph{spine}), a \emph{comb} of eight short horizontal walls sticking out from it, and a horizontal wall at the top (the \emph{ceiling}) that runs on to the next input cell. The tracks of all the input cells join up into one long track along the whole input row. It is like a fuse that sets off the computation.

To light the fuse, a single firefly, the \emph{runner}, is released at the foot of the wall in the first input cell and runs quickly along this track. In each cell it climbs up the spine, traverses each finger of the comb, and continues along the ceiling into the next neighbor cell. Its path through one input cell takes exactly 1,403 frames, precisely the time between neighboring cells of a generation. Thus it reaches each successive input cell exactly when that cell must fire. The comb is what sets this delay: the total length of the comb's fingers fix the path's length, along with a single one-square jog in the spine that makes its total length odd (1,403). The track is a fuse, and releasing the runner lights it; from then on, everything that happens is the cave's own physics.

In each ``1'' cell there is a structure we call a \emph{tap}: this is a fly spring waiting at the comb's top finger. The runner brushes the tap transparently as it passes, without being affected by it, and this causes the tap to precisely launch a signal glider onto the cell's R input lane, at the exact frame when an R input would actually arrive. From there the cell behaves just as an ordinary cell does in the input case L = C = 0, R = 1, using only the parts that that case uses: the signal glider sets off the R trigger springs, which build a TR token. The signal glider is then eaten. The TR token travels to the output spring, where it forms an output signal glider that leaves the cell exactly as it would normally. This is a ``1'' output because Rule 110 gives ``1'' for an input of ``0 0 1''. A ``1'' input cell has just 22 flies (the 8 flies of the tap, the 12 of the trigger and output springs, and two single-fly eaters), plus the track (``fuse'') of 865 wall squares. A ``0'' cell holds only the track. At the end of the input row, to terminate the fuse, the last stretch of ceiling wall is shortened, and a single firefly eater spinning at its tip swallows the runner.

\subsection*{Glider-gun simulation in Boulder Dash}

Using this fuse mechanism, we set up the lattice of Rule 110 Boulder Dash cave cells to carry out the glider-gun simulation. We built generation 1 of the lattice, the input row, from the fuse-timed input cells described above. Everything in the simulation was set up at the start, and all input cells triggered themselves according to the precise timing required. No further intervention of any kind was required after the simulation started. We ran the complete 699 generations in ``full mode'', with all structures of every cell present in the cave from the start to the end of the simulation. This comprised a total of 29,335,191 flies and ran for 3,112,747 frames. We ran the simulation on 64 cores of a cluster node, and it took approximately 3 days. When the simulation ended, we found that every one of the 488,601 cells read from the cave produced exactly the value Rule 110 prescribes (279,462 ones and 209,139 zeros). No unexpected collision was detected anywhere in the entire simulation.

The second part of the accompanying video illustrates this run, starting from lighting the fuse of the input cells, and continuing onwards to the glider collision. Its close-ups show cells computing with real flies. Then the view pulls back to show the entire lattice. Individual flies can no longer be seen, and each cell is colored by its Rule 110 value at the moment the cell's output is determined.

\section{Universality}\label{sec:univ}

\begin{theorem} For every Turing machine M and input w, there is a configuration of fireflies, butterflies and brick walls on the unbounded grid, periodic outside a finite region, whose evolution under the Boulder Dash rules of Section~\ref{sec:rules} simulates M on w.\end{theorem}

\begin{proof} By Cook \cite{r9}, Rule 110 simulates any Turing machine from an initial row that is periodic to the left, arbitrary on a finite stretch, and periodic to the right. Given such a row, we place the lattice of Section~\ref{sec:tiling} in the cave and seed the first generation with input cells that will emit a signal glider on the output path whenever the cell holds a ``1''. Since both the lattice and the row are periodic away from a finite region, the configuration is too.

Two facts carry the induction over generations.

\begin{enumerate}
\item \textbf{The cell is correct.} If a cell's inputs are present or absent at the prescribed times on the prescribed paths, its output is present exactly when Rule 110 gives a ``1'', at the prescribed time on the prescribed path. We verified this by simulating all eight input cases.
\item \textbf{Cells do not interfere.} No glider of one cell disturbs any structure or glider of another, except its output glider acting as an input to its three successors. Because the lattice is periodic, each cell meets the same finite set of neighbors in the same relative positions and times. Which gliders a cell's neighbors contain depends only on the values of finitely many nearby cells, so non-interference is a finite check. We checked it exhaustively. Flies interact only with adjacent squares, so we computed a cell's \emph{footprint}: every square its flies and walls occupy, and every square any of its non-input gliders visits, in all eight cases. Only two other cells have footprints within six squares of it, namely $(i{-}1,k{+}1)$ and $(i{+}1,k{-}1)$, and besides its own three inputs, only two signal lanes, from $(i,k{-}2)$ and $(i,k{-}1)$, carry a glider within six squares of it before that glider is eaten. We simulated the cell with those two neighbors, setting each of the seven signal lanes that feed the three cells or pass nearby to be independently present or absent. In all $2^{7} = 128$ combinations, each of the three cells produced exactly the Rule 110 value of its inputs, and only signal gliders remained moving near the cell. The lattice runs of Section~\ref{sec:results} confirm the same thing on a large scale.
\end{enumerate}

By induction on i, the outputs of generation i encode row i of Rule 110. The cave therefore follows the Rule 110 evolution of the initial row, and so simulates M on w.\end{proof}

The simulation is efficient. One generation of Rule 110 costs 3,047 frames of cave time, and each cell occupies a bounded area, so the overhead over Rule 110 is a constant factor. Neary and Woods showed that Rule 110 simulates Turing machines in polynomial time \cite{r13}; the cave inherits this property.

\subsection*{Scope and caveats}

\begin{itemize}
\item \textbf{An unbounded cave.} The original game limits a cave to 40 × 22 squares and imposes a time limit. As with every universality result for a physical game, ours concerns the rules on an unbounded field.
\item \textbf{Infinite initial configuration.} The initial configuration is infinite but periodic, as in Cook's theorem itself. This is the standard notion of universality for cellular automata.
\item \textbf{Computer-assisted lemmas.} Both lemmas rest on exhaustive simulation of finitely many cases, not on a hand proof. We make the simulator, the cell and the lattice data publicly available, at \url{https://github.com/m0s0lawrence/boulderdash-turing}, so that the checks can be repeated.
\item \textbf{Fidelity to the original.} Our simulator follows the documented rules of the original game engine and agrees frame for frame with a full re-implementation of the game.
\end{itemize}

\section{Conclusion}\label{sec:concl}

Boulder Dash is Turing-complete. Three elements of the game: fireflies, butterflies and brick wall, following the game's original movement rules, can simulate Rule 110 and therefore any computation. Our proof relies on several kinds of devices: gliders that carry signals, springs that turn one glider into others, eaters that clean up, and fiber, a lone fly racing along a wall, which circumvents the speed limits of any glider-only design.

Our cell can probably be made smaller. Our first fiber cell spanned 1,029 × 144 squares, took 144,235 squares of the plane, and used 5,787 frames per generation. Bringing the input lanes from 79 to 25 squares apart and replacing a long glider route with a staircase fiber cut this to 34,944 squares and 3,047 frames. What limits the cell now is mostly the density of its neighbors' lanes, which cross it every 25 squares. Fiber might also replace gliders more widely, giving a design built mostly from walls.

We demonstrated that the cave lattice can run the machinery that enables universality in Rule 110. A starting row encoding three of Rule 110's gliders was simulated in Boulder Dash. It evolved following the system's rules exactly: the gliders collided, assembled a glider gun, and fired it, cell by cell, exactly as Rule 110 does. The input row was fully built into the cave, so that the whole computation was set up once. It was lit, like a fuse, by releasing a single firefly.

Our result complements an earlier proof of the NP-hardness of solving Boulder Dash levels \cite{r4,r5}. That result said that playing the game is hard. Our result proves that a Boulder Dash cave can carry out any possible computation, even with no player at all.

\section*{Code and video}

\noindent The simulator, the cell and lattice data, all the checks described here, and example caves in the Boulder Dash Common File Format:

\noindent \url{https://github.com/m0s0lawrence/boulderdash-turing}

\noindent The accompanying video, showing the 200-generation run and the glider-gun run:

\noindent \url{https://youtu.be/HRq1BEgVNGo}

\end{document}